\documentclass[12pt]{article}
\usepackage{amssymb}
\usepackage{amsmath}
\usepackage{mathrsfs,dsfont}
\usepackage{mathtools}
\usepackage{amsfonts}
\usepackage{cite} 
\usepackage[english]{babel}
\usepackage{hyperref}
\usepackage{xcolor}
\usepackage{enumitem}
\usepackage{graphicx}
\usepackage{subcaption}
\usepackage{braket}
\usepackage{lmodern}
\DeclareMathSizes{5}{5}{3}{2} 

\renewcommand{\theequation}{\arabic{equation}}
\newcommand{\be}{\begin{equation}}
\newcommand{\ee}{\end{equation}}
\newcommand{\bea}{\begin{array}}
\newcommand{\ea}{\end{array}}
\newcommand{\beqa}{\begin{eqnarray}}
\newcommand{\eeqa}{\end{eqnarray}}
\newcommand{\bean}{\begin{eqnarray*}}
\newcommand{\eean}{\end{eqnarray*}}

\newcommand{\R}{{\mathbb{R}}}

\def\up#1{\leavevmode \raise.16ex\hbox{#1}}

\newcommand{\gapproxeq}{\lower
.7ex\hbox{$\;\stackrel{\textstyle >}{\sim}\;$}}
\newcommand{\lapproxeq}{\lower .7ex\hbox{$\;\stackrel
{\textstyle <}{\sim}\;$}}
\renewcommand{\theequation}{\thesection.\arabic{equation}}
\newcounter{appendice}

\def\thebibliography#1{{\bf REFERENCES\markboth
{REFERENCES}{REFERENCES}}\list
{[\arabic{enumi}]}{\settowidth\labelwidth{[#1]}\leftmargin\labelwidth
\advance\leftmargin\labelsep
\usecounter{enumi}}
\def\newblock{\hskip .11em plus .33em minus -.07em}
\sloppy
\sfcode`\.=1000\relax}

\def\BI{{\rm 1\!l}}

\begin{document}

\centerline{\LARGE Representations of the Quantum World Sheet}
\vskip 1cm

\begin{center}
 A. Stern*\footnote{astern@ua.edu} and   Chuang Xu$^\dagger$\footnote{cxu24@crimson.ua.edu}  
\end{center}
\vskip 1.5 cm

\begin{center}
 { *Department of Physics, University of Alabama,\\ Tuscaloosa,
Alabama 35487, USA\\}
\end{center}

\begin{center}
{$^\dagger$ School of Future Education, Qingdao Hengxing University of Science and Technology,\\ Qingdao 266100, China}
\end{center}
\vskip 0.5cm

\begin{abstract}
We examine classical rotationally invariant solutions to a three-dimensional bosonic matrix model on a Minkowski background. They are the matrix analogues of the world sheets of circular strings. Utilizing a harmonic oscillator basis, we express the matrix equations of motion in terms of recursion relations. Nontrivial solutions  are obtained after introducing a source in the matrix equations. The solutions are characterized by a  conserved quantity $q$ entering in the recursion relations. Below a critical value $q_c$,  it has a continuous spectrum, and the matrix solutions are infinite-dimensional,   with a continuum limit corresponding to world sheets with Euclidean signature. Above $q_c$, it has a discrete spectrum, and the matrix  representations are finite-dimensional,  with a continuum limit corresponding to world sheets with Lorentzian  signature. The  latter   representations  require the inclusion of a sink, as well as a source. The discrete values of $q$ accumulate at the critical value,  reminiscent of the spectrum of the hydrogen atom.

\end{abstract}
\section{Introduction}
\setcounter{equation}{0}

Matrix models, and in particular the IKKT model,\cite{Ishibashi:1996xs} have been employed for the purpose of obtaining emergent space-time geometries.\cite{Steinacker:2010rh}  For the case where the continuum limit of a matrix model is a two-dimensional Poisson manifold $\Sigma$, there is a well known connection between the equations of motion for the matrix model and those for a relativistic string.\cite{Arnlind:2012cx}  The connection is based on an association of  the Poisson structure on $\Sigma$ with the measure on the string world sheet.  Thus given classical solutions for the relativistic string, one can obtain solutions to the matrix equations in the continuum limit.  Here we address the question of how to obtain the matrix analogues of the string solutions away from the continuum limit.  We find that for the solutions of interest it is necessary to introduce source terms in the matrix equations.  We also find that there are both infinite- and finite-dimensional representations of the algebra generated by the matrices, with a continuous and a discrete spectrum, respectively, for a certain dimensionless quantity characterizing the solutions.

Here we specialize to  a three-dimensional version of the IKKT model  in a Minkowski background and in the absence of fermionic degrees of freedom, as this will be sufficient for our purposes.  It is expressed in terms of three Hermitian matrices $Y^\mu$, $\mu=0,1,2$.  The action has the usual form
\be S_{\scriptscriptstyle {\rm MM}}=\frac 12{\rm Tr}\left([Y^\mu,Y^\nu][Y_\mu,Y_\nu]\right)\;,\label{SMM}\ee
where indices are raised and lowered using the Minkowski metric $\eta_{\mu\nu}={\rm diag}(-1,1,1)$.  (\ref{SMM}) is invariant under the action of the three-dimensional Poincar\'e group, i.e., under Lorentz transformations of $Y^\mu$ and under translations $Y^\mu\mapsto Y^\mu+c^\mu\BI$, where $c^\mu$ are constants and $\BI$ is the identity matrix.  The equations of motion following from variations of $Y_\nu$ in (\ref{SMM}) are
\be [[Y^\mu,Y^\nu],Y_\mu]=0\;.\label{matrdyncs}\ee
We shall restrict our attention to configurations which have rotational symmetry in the $1-2$ plane.  In the continuum limit such configurations can correspond to circular strings. The continuum solutions include, in addition to the usual solution for an expanding and then collapsing string loop, a solution for which the radius of the string grows indefinitely.  The induced metric on the world sheet is Lorentzian for the former solution and Euclidean for the latter.  There is also an intermediate solution for which the induced metric is singular.

In order to obtain the matrix analogues of the continuum solutions we utilize a harmonic oscillator basis, writing the matrices as non-linear functions of the oscillator variables.  The method is analogous to that of Holstein and Primakoff,\cite{Holstein:1940zp} which has found application in various contexts.\cite{Manko:1996ppt,Alexanian:2000uz} The matrix equations can thereby be written as recursion relations.  Of particular interest is a quantity $J$ which is conserved in the course of the recursion and which is in the center of the algebra.  However, the matrix equation of motion acting on the oscillator ground state requires this quantity to vanish.  For a nonvanishing string radius the resulting solutions exhibit no time evolution.  We can circumvent this difficulty by introducing a source in the equation of motion for $Y^0$ at the oscillator ground state.  The strength ${\cal J}$ of the source determines the value of the conserved quantity.  It is thus the presence of the source which allows for the matrix analogues of evolving circular strings.

The solutions to the modified matrix equations can be classified according to the value of the dimensionless real positive quantity $q$ which is constructed  from ${\cal J}$.  The spectrum for $q$ contains a continuous part and a discrete part.  The continuous spectrum occurs  below  a critical value $q_c$.  There we get  infinite-dimensional Hermitian representations for $Y^\mu$, which lead to the continuum solutions of Euclidean signature.    For $q>q_c$ the recursion relations, if continued indefinitely, would be inconsistent with the hermiticity of the matrices.  This is remedied by introducing a sink at an excited oscillator state to cancel the source at the ground state. (The inclusion of  source/sink terms  breaks the  Lorentz symmetries of the background space.) In order to obtain such a representation the recursion must terminate at that excited  state, in the sense that the raising operator constructed from $Y^\mu$ annihilates that state.   This leads to finite dimensional  matrix representations.  It furthermore  imposes restrictions on the allowed values of $q$, and a discrete spectrum for $q>q_c$ results.
For  matrix representations of sufficiently large dimension one recovers  the  world sheet of the expanding and collapsing string.  The critical value $q_c$ is associated with the singular continuum solution.

The occurrence of a continuous and a discrete spectrum, associated with the infinite- and finite-dimensional representations, respectively, is reminiscent of the hydrogen atom, with its continuous spectrum of scattering states and discrete spectrum of bound states.  As in the case of the hydrogen atom there is a threshold separating the two types of solutions.  The analogy is further suggested by the fact that the continuum approximation of the recursion relation agrees with the equation of motion for a particle in an attractive $-1/x$ potential.  Here, however, the quantity having the continuous and discrete spectrum is not an energy, but rather the dimensionless parameter $q$ characterizing the representations of the quantum world sheet.

Various approaches to the construction of noncommutative minimal surfaces have been considered in the literature.\cite{Arnlind:2019iik,
Hoppe2021,HKL,FelderHoppe}   Rotationally invariant surfaces embedded in three-dimensional Euclidean space were previously studied by   Arnlind, Hoppe and Kontsevich \cite{Arnlind:2019iik}.  The matrix equations were written in terms of recursion relations, and  were utilized in obtaining the quantum analogue of the catenoid. The recursion relations  we obtain differ from those  in  \cite{Arnlind:2019iik} by a relative sign, due to our choice of a Minkowski background. As we shall see, this difference has important consequences for the allowed representations. Furthermore, as stated above, in order to recover the world sheets of evolving circular strings we must modify the matrix equations with inclusion of source/sink terms.

The outline for the rest of this article is as follows.  In section 2 we review the connection between the dynamics of the matrix model in the continuum limit and that of the relativistic string, along with the corresponding conserved currents.  We then specialize to rotationally invariant configurations and recover the three types of continuum solutions.  In section 3 we obtain the matrix analogues of these solutions.  We explain the need for the source and sink terms in the matrix equations, determine the allowed values of $q$ for the first few finite-dimensional representations, and compare the numerical solutions to the recursion relations with the continuum solutions.

\section{The Continuum limit}

\subsection{Continuum dynamics and conservation laws}

In the continuum limit  the matrices $Y^\mu$ are replaced by functions $y^\mu$ on a two-dimensional Poisson manifold $\Sigma$.  $y^\mu$ are the embedding coordinates for $\Sigma$ in three-dimensional Minkowski space. Commutator brackets $[\;,\;]$ of matrices are replaced by Poisson brackets $\{\;,\;\}$ of the corresponding functions  on $\Sigma$ .    The continuum limit of the matrix equations (\ref{matrdyncs}) is 
\be \{\{y^\mu,y^\nu\},y_\mu\}=0\;.\label{clofeom}\ee

  To specify the Poisson structure we shall  introduce   some positive nonvanishing function $h(\sigma)$   in  a  region of interest on $\Sigma$ coordinatized by $\sigma=(\sigma^0,\sigma^1)$.  The Poisson brackets of two functions ${\cal F}$ and ${\cal G}$ can be written as
\be \{{\cal F},{\cal G}\}=\theta^{ab}(\sigma)\partial_a{\cal F}\partial_b{\cal G}\;,\label{thpsbct}\ee
\be \theta^{ab}(\sigma)=\epsilon^{ab}h(\sigma)\;,\label{introh}\ee
where $\epsilon^{ab}=-\epsilon^{ba}$, with $ \epsilon^{01}=1$, and derivatives $\partial_a$ are with respect to $\sigma^a$.  Upon introducing the integration measure $d\mu=\frac{d^2\sigma}{h(\sigma)}$, we recover the trace property
\be \int_\Sigma d\mu\,\{{\cal A},{\cal B}\}{\cal C}=\int_\Sigma d\mu\,{\cal A}\{{\cal B},{\cal C}\}\;,\ee
for any functions ${\cal A},{\cal B},{\cal C}$ on $\Sigma$, assuming all boundary terms vanish.  We can use this property to construct an action
\be S_{c.l.}=\frac 12\int_\Sigma d\mu\,\{y^\mu,y^\nu\}\{y_\mu,y_\nu\}\;,\ee
which yields (\ref{clofeom}) upon varying $y_\nu$.

  Like with  (\ref{SMM}), $S_{c.l.}$ is invariant under translations and Lorentz transformations.  The corresponding  conserved N\"other currents are, respectively,
\beqa
j^{\rho a}_{\scriptscriptstyle {\rm matrix}}&=&\epsilon^{ab}\{y^\rho,y_\nu\}\partial_b y^\nu\;,\label{jtrans}\cr&&\cr
j^{(\rho\sigma)a}_{\scriptscriptstyle {\rm matrix}}&=&y^\sigma j^{\rho a}_{\scriptscriptstyle {\rm matrix}}-y^\rho j^{\sigma a}_{\scriptscriptstyle {\rm matrix}}\;,\label{jmatrix}
\eeqa  up to an overall normalization.
  The conservation of $j^{\rho a}_{\scriptscriptstyle {\rm matrix}}$ follows directly from (\ref{clofeom}), since
\be \partial_a j^{\rho a}_{\scriptscriptstyle {\rm matrix}}=\frac 1h\{\{y^\rho,y_\nu\},y^\nu\}=0\;.\ee
The conservation of the remaining currents then follows upon noting that $\partial_a\left(y^\sigma j^{\rho a}_{\scriptscriptstyle {\rm matrix}}\right)=j^{\rho a}_{\scriptscriptstyle {\rm matrix}}\partial_a y^\sigma=\frac 1h\{y^\rho,y_\nu\}\{y^\sigma,y^\nu\}$ is symmetric in $\rho$ and $\sigma$.  The corresponding  charges are defined on a time slice $L_{\sigma^0}$ of $\Sigma$,
\beqa Q^\rho_{\scriptscriptstyle {\rm matrix}}&=&\int_{L_{\sigma^0}}d\sigma^1\,j^{\rho 0}_{\scriptscriptstyle {\rm matrix}}\;,\cr&&\cr
Q^{(\rho\sigma)}_{\scriptscriptstyle {\rm matrix}}&=&\int_{L_{\sigma^0}}d\sigma^1\,j^{(\rho\sigma)0}_{\scriptscriptstyle {\rm matrix}}\;,\label{Qmatrix}\eeqa
and are independent of $\sigma^0$, provided that boundary terms do not contribute.  Of particular interest for us in section 3 will be the charge associated with translations in $y^0$.

\subsection{Connection to the relativistic string}
We next review the known correspondence of the above dynamics with that of the relativistic string.\cite{Arnlind:2012cx}   The correspondence is valid  provided  the induced metric on the world sheet is nondegenerate.  (In the following subsection, we illustrate that one can have a rotationally   invariant solution to the matrix equations in the continuum limit (\ref{clofeom}), which has no string  counterpart.) Here we consider  relativistic strings  embedded in three-dimensional Minkowski space. Let  $\Sigma$ now denote the string world sheet, which we again coordinatize with $\sigma$, taking $y^\mu(\sigma)$ to be the string coordinates.  The induced metric tensor on the world sheet is
\be \gamma_{ab}=\eta_{\mu\nu}\partial_a y^\mu\partial_b y^\nu\;,\ee
and we denote its determinant by $\gamma$.  The standard string action (up to an overall constant) is
\be S_{\scriptscriptstyle {\rm string}}=\int_\Sigma d^2\sigma\sqrt{|\gamma|}\;.\label{sawoespc}\ee
We allow for either sign of $\gamma$, but assume that $\gamma\ne0$ in deriving the equations of motion.  Ignoring boundary terms, variations in $y_\nu$ give
\be \partial_a p^{a\nu}=0\;,\qquad p^{a\nu}=\sqrt{|\gamma|}\,\gamma^{ab}\partial_b y^\nu\;.\label{streom}\ee 

 The natural diffeomorphism invariant measure on the string world sheet is $d^2\sigma\sqrt{|\gamma|}$.  
In the correspondence with the dynamics of matrix models in the continuum limit one identifies this invariant measure  with the integration measure on the Poisson manifold.   Up to an overall factor,
\be h(\sigma)=\frac 1{\sqrt{|\gamma|}}\;.\label{idhw1sqrtg}\ee
This equation need not be imposed as an extra condition.  Rather it results from the dynamics of the matrix model in the continuum limit.
 To see how the equations of motion (\ref{clofeom}) and (\ref{streom}) are related we use (\ref{thpsbct}) and (\ref{introh}) to write the left hand side of (\ref{clofeom}) as
\beqa
\{\{y^\mu,y^\nu\},y_\mu\}&=&h\epsilon^{ab}\epsilon^{cd}\partial_a\left(h\gamma_{bc}\partial_d y^\nu\right)\cr&&\cr
&=&-h\partial_a\left(h\gamma\gamma^{ab}\partial_b y^\nu\right)\cr&&\cr
&=&-\frac 12\partial_a(h^2\gamma)\gamma^{ab}\partial_b y^\nu
-\frac{h^2\gamma}{\sqrt{|\gamma|}}\partial_a\left(\sqrt{|\gamma|}\gamma^{ab}\partial_b y^\nu\right)\;,\label{totoon}
\eeqa
after using  $\epsilon^{ab}\epsilon^{cd}\gamma_{bd}=\gamma\gamma^{ac}$.
The contraction of  the last term in (\ref{totoon}) along the tangent direction $\partial_c y_\nu$ vanishes.  This is because
\beqa \partial_a\left(\sqrt{|\gamma|}\gamma^{ab}\partial_b y^\nu\right)\partial_c y_\nu&=& \partial_a\left(\sqrt{|\gamma|}\gamma^{ab}\partial_b y^\nu\partial_c y_\nu\right)-\sqrt{|\gamma|}\gamma^{ab}\partial_b y^\nu\partial_a\partial_cy_\nu\cr&&\cr &=& \partial_c\sqrt{|\gamma|}-\frac 12\sqrt{|\gamma|}\gamma^{ab}\partial_c\gamma_{ab}\;,\eeqa
which is identically zero.   The  equations of motion (\ref{clofeom}) then imply that $\partial_c(h^2\gamma)=0$, or
 (\ref{idhw1sqrtg}).  Thus we recover the string equations of motion from the matrix equations in the continuum limit.  The argument holds for either signature of the world sheet metric.

There is also a correspondence between the conserved currents in the two approaches. The Killing vectors for three-dimensional Minkowski space are
\be \partial_\mu\qquad {\rm and}\qquad y_\mu\partial_\nu-y_\nu\partial_\mu\;.\ee Let us denote them by $K^A=K^{A\nu}\partial_\nu$. Their associated conserved currents are
\be j^{Aa}_{\scriptscriptstyle {\rm string}}=p^{a\nu}K^A_\nu\;,\qquad\partial_a j^{Aa}_{\scriptscriptstyle {\rm string}}=0\;,\label{jAa}\ee
leading to the conserved charges
\be Q^A_{\scriptscriptstyle {\rm string}}=\int_{L_{\sigma^0}}d\sigma^1\,j^{A0}_{\scriptscriptstyle {\rm string}}\;.\label{mchrg}\ee  To see the correspondence consider, for example, translation symmetry:  One gets  $ j^{a\nu}_{\scriptscriptstyle {\rm string}}=p^{a\nu}$, whose conservation trivially follows from the equation of motion.
The corresponding conserved current for matrix dynamics is given in (\ref{jmatrix}).  After imposing  (\ref{idhw1sqrtg}) it becomes
\be j^{\rho a}_{\scriptscriptstyle {\rm matrix}}=h\gamma\gamma^{ab}\partial_b y^\rho={\rm sgn}(\gamma)\,p^{a\rho}\;.\ee
  Thus, up to a sign depending on the signature of the world sheet metric and our choice of normalization, it agrees with the corresponding string current.  A similar statement holds for the Lorentz currents.

\subsection{Circular strings}

Here we look for solutions where the Poisson manifold/world sheet is a cylinder, $\Sigma=\R\times S^1$, $\R$ being associated with the time coordinate.  In the context of strings this corresponds to the world sheet of a closed string.  We denote its coordinates by $(\sigma^0,\sigma^1)=(\tau,\sigma)$, $0\le\sigma<2\pi$.  For rotationally invariant configurations we can write
\be y^0=\tau\qquad y^1=a(\tau)\sin\sigma\qquad y^2=a(\tau)\cos\sigma\;,\label{crcstrng}\ee
where $a$ denotes the radius of the string.  The condition $y^0=\tau$ can be regarded as a gauge fixing of the reparametrization symmetry.  We shall assume that the time coordinate $y^0$ parametrizes the entire evolution of the string.  This does not exclude the possibility of real singularities, such as initial and final singularities when $a$ vanishes.

String solutions are easily obtained by integrating the conserved charge associated with time translation symmetry.
 From (\ref{mchrg}) this conserved charge is
\be Q_{\scriptscriptstyle {\rm string}}=\int_0^{2\pi}d\sigma\,p^{\tau 0}\;.\label{Qzero}\ee
Using (\ref{crcstrng}) we get  the induced metric
\be \gamma_{\tau\tau}=-1+\dot a^2\qquad \gamma_{\sigma\sigma}=a^2\qquad \gamma_{\tau\sigma}=0\;,\ee
where the dot denotes a $\tau-$derivative.  For $\gamma<0$, we then get the following constant of integration
\be C=-\frac{Q_{\scriptscriptstyle {\rm string}}}{2\pi}=\frac a{\sqrt{1-\dot a^2}}\;.\label{fofltspc}\ee
More generally, we can characterize the solutions for either signature of the world sheet metric by the constant $C^2=\frac{a^2}{1-\dot a^2}$.  $C$ is imaginary for the case of Euclidean signature.  In that case it is $|C|$, rather than $C$, which is proportional to the magnitude of the real string charge.  The result for the initial condition $a(0)=0$, choosing the expanding branch, is the well known solution
\be a(\tau)=C\sin\frac{\tau}{C}\;.\label{fltlsol}\ee
For $C$ real and positive and $0\le\tau\le C\pi$, it describes an expanding and then collapsing string loop.  In this case, $\gamma=a^2(-1+\dot a^2)<0$ away from the end points, and so the world sheet metric is Lorentzian.  There is then an upper limit on $|\dot a|$.  Alternatively, writing $C=i|C|$ in (\ref{fltlsol}), one gets the hyperbolic trajectory \be a(\tau)=|C|\sinh\frac{\tau}{|C|}\label{hyptraj}\ee  The world sheet signature is Euclidean in this case since $\gamma=a^2(-1+\dot a^2)>0$ for $\tau>0$.

From section 2.2 we know that we recover the same solutions to the matrix equations (in the continuum limit) after making the correspondence (\ref{idhw1sqrtg}).  As noted above,  it is not necessary to impose (\ref{idhw1sqrtg}) because the relation results dynamically.  Let us substitute the ansatz (\ref{crcstrng}), along with $h=h(\tau)$, directly into the matrix equations (\ref{clofeom}).  We get
\beqa h\frac d{d\tau}(ha^2)&=&0\cr && \cr h^2a+ha\frac d{d\tau}(ha\dot a)&=&0\;.\label{circmatrixeq}\eeqa
For nonvanishing $h$ and $a$, the former equation gives $ha^2=$constant.   This constant is proportional to the conserved charge associated with translations in $y^0$,  i.e., from the ansatz (\ref{crcstrng}) it follows that \be j^{0\tau}_{\scriptscriptstyle {\rm matrix}}=ha^2\label{jayzero}\ee  Substituting  $h\propto \frac 1{a^2}$ into the latter equation  in (\ref{circmatrixeq}) gives $a\ddot a-\dot a^2+1=0$, and thus
\be \frac d{d\tau}\left(\frac{\dot a^2-1}{a^2}\right)=0\;.\ee
For a nonzero value of $\frac{\dot a^2-1}{a^2}$, we can again write the solution in the form (\ref{fltlsol}) or (\ref{hyptraj}, for the initial condition $a(0)=0$ and the expanding branch.  As mentioned above, there was no need to impose the condition (\ref{idhw1sqrtg}).  Rather, it follows from the dynamics. Upon using $C^2=\frac{a^2}{1-\dot a^2}$ we have
\be h\propto\frac 1{a^2}\propto\frac 1{a\sqrt{|1-\dot a^2|}}=\frac 1{\sqrt{|\gamma|}}\;,\ee
for $C^2$ finite and nonzero.  The overall constant in $h$ is not determined from the matrix equations of motion and can be chosen to give the normalization in (\ref{idhw1sqrtg}).

In summary there are two types of solutions to the matrix model in the continuum limit, which agree with the string solutions.  They are (\ref{fltlsol}), which is associated with Lorentzian signature, and (\ref{hyptraj}), which is associated with a Euclidean  signature.  Respectively, they have $C^2>0$ which we label type i), and  $C^2<0$ which we  label  ii).
There is also a singular solution, which we label type iii). It has $\dot a=\pm1$, corresponding to $|C^2|\rightarrow\infty$. The induced metric is singular in this case. If we maintain the normalization of the Poisson structure in (\ref{idhw1sqrtg}), then $h$ diverges in this limit, and consequently both the string and Poisson descriptions become singular. However, the  equations (\ref{circmatrixeq}) are satisfied $\dot a=\pm 1$ with  $ha^2$ equal to a {\it  finite} constant, say $\kappa$.  Thus
\be a=\pm \tau\qquad\quad h=\frac \kappa{\tau^2}\label{singcntsl}\ee
 In this case  the Poisson structure is well defined away from $\tau=0$, but   the correspondence (\ref{idhw1sqrtg}) cannot be made since  $|C^2|\rightarrow\infty$ and the induced metric tensor is singular.  So this is an example of a solution to the matrix equations in the continuum limit (\ref{clofeom}), which has no string theory counterpart.

 In the next section we shall examine the matrix analogues of all three types of continuum solutions: (\ref{fltlsol}),  (\ref{hyptraj}) and (\ref{singcntsl}).

\section{Matrix solutions}
\setcounter{equation}{0}
\renewcommand{\theequation}{\thesection.\arabic{equation}}
Here we obtain  rotationally invariant solutions to the matrix equations (\ref{matrdyncs}).  The procedure utilizes the harmonic oscillator basis,
in a manner analogous to that of Holstein and Primakoff.\cite{Holstein:1940zp}   
The Hermitian matrices $Y^\mu$, $\mu=0,1,2$, will  generate an associative algebra ${\cal A}$ subject to rotational symmetry.  
After expressing   $Y^\mu$ in a harmonic oscillator basis, the matrix equations  will  lead to recursion relations which can be numerically integrated. A similar procedure was utilized in \cite{Arnlind:2019iik}  to obtain the quantum analogue of a catenoid embedded in three-dimensional Euclidean space. In fact, the recursion relations obtained below differ from those found there only by a relative sign, which results from our choice of a Minkowski background. As we shall see, this difference has important consequences for the representations of the algebra generated by the matrices $Y^\mu$. Another distinction is that we shall find it necessary to introduce source/sink terms in the matrix equations in order to obtain the matrix analogues of the continuum solutions of section 2.

It is  convenient to first define matrices $Y_\pm=Y^1\pm iY^2$, satisfying
\be Y_\pm^\dagger=Y_\mp\label{yplsy}\ee
Another useful definition is
\be R^2=\frac 12\left(Y_+Y_-+Y_-Y_+\right)\label{maofasq}\ee
$R^2$ serves as a matrix analogue of the string radius squared.
We next introduce standard raising and lowering operators, $\hat b^\dagger$ and $\hat b$ along with the number operator $\hat n$:
\be [\hat b ,\hat b^\dagger]=\BI\qquad\;\; \hat n=\hat b^\dagger \hat b\;,\label{bbdager}\ee
and write
\be Y_+=f(\hat n+1)\hat b\qquad\;\; Y_-=\hat b^\dagger f(\hat n+1)\;,\label{Yplusminu}\ee
where $f$ is a Hermitian function of $\hat n$.  This is consistent with (\ref{yplsy}).  Concerning $Y^0$, by rotational symmetry it should depend  only  on $\hat n$, $Y^0=Y^0(\hat n)$.  Using $f(\hat n+1)\hat b=\hat bf(\hat n)$, which holds for  polynomial functions $f$, the  matrix analogue of the string radius squared (\ref{maofasq}) is
 \be R(\hat n)^2=\frac 12\left(F(\hat n+1)+F(\hat n)\right)\;,\label{AsqintN}\ee
where  \be F(\hat n)=\hat n f(\hat n)^2\label{capF}\ee
The commutation relations resulting from (\ref{bbdager}) and (\ref{Yplusminu}) are  
 \beqa  [Y_+,Y_-]&=&F(\hat n+1)-F(\hat n)\cr&&\cr  [Y^0(\hat n), Y_+]&=&Y_+\,\left(Y^0(\hat n-1)-Y^0(\hat n)\right)\cr&&\cr [Y^0(\hat n),Y_-]&=&-\left(Y^0(\hat n-1)-Y^0(\hat n)\right)\,Y_-\label{nlincr}\eeqa
Upon substituting them into the equations of motion (\ref{matrdyncs})  we get
\be F(\hat n+1)\left(Y^0(\hat n+1)-Y^0(\hat n)\right)\,- \,F(\hat n)\left(Y^0(\hat n)-Y^0(\hat n-1)\right)\,=0 \label{fltmmeq1}
\ee
and
\be \left(Y^0(\hat n)-Y^0(\hat n-1)\right)^2+\frac 12 F(\hat n+1)-F(\hat n)+\frac 12 F(\hat n-1)=0\label{fltmmeq2}\ee
Let us define 
\be J(\hat n) =F(\hat n)\left(Y^0(\hat n)-Y^0(\hat n-1)\right)\,\label{fltcntrlchrg}\ee  This is the matrix analogue of the current density (\ref{jayzero}).
From (\ref{fltmmeq1}) we have the operator version of a conservation law, $ J(\hat n+1) = J(\hat n) $.  Furthermore, \be [J(\hat n+1), Y_+]=Y_+\,\left(J(\hat n)-J (\hat n+1)\right)=0\,,\ee and since $ J(\hat n)$ also commutes with $F(\hat n)$ and  $Y^0(\hat n)$,  it is in the center of the algebra.

We next introduce the standard harmonic oscillator Hilbert space basis $ \{\ket{n},\; n=0,1,2,\cdots\}$,
and denote \be Y^0(\hat n)\ket{n}=Y^0_n\ket{n}\quad \quad F(\hat n)\ket{n}=F_n\ket{n}\label{thehobasis}\ee $Y_-$ and $Y_+$ play the role of deformed raising and lowering operators, respectively, on this basis
\be Y_-\ket{n}=\sqrt{F_{n+1}}\ket{n+1}\qquad\quad Y_+\ket{n}=\sqrt{F_{n}}\ket{n-1}\ee
$Y_+$ annihilates the ground state, since  from (\ref{capF})  $ F_0=0$.  
From the equations of motion (\ref{fltmmeq1}) and  (\ref{fltmmeq2}) we  get two recursion relations for two functions $F_n$ and $Y^0_n$
\beqa
 F_{ n+1}&=&-2\left(Y^0_n-Y^0_{ n-1}\right)^2 +2F_n-F_{n-1}\;,\qquad n\ge 1\label{Fnflt}\\&&\cr
Y^0_{ n+1}&=&\frac{F_n\left(Y^0_n-Y^0_{ n-1}\right)}{ F_{n+1}}+Y^0_n\;,\qquad n\ge 1
\label{fltsqnc}\eeqa
If we also write $J(\hat n)\ket{n}=J_n\ket{n}$, $n\ge 1$, then from (\ref{fltmmeq1}) we see that \be J_n =F_n\left(Y^0_n-Y^0_{n-1}\right)\; ,\qquad n\ge 1\;,\label{Jsubnflt}\ee is independent  of  $n$
\be J_n =J\; ,\qquad n\ge 1\;\label{fltconst}\ee 
We can write the recursion relations (\ref{Fnflt}) and (\ref{fltsqnc}) in terms of the conserved quantity
\beqa
 F_{ n+1}&=&-2\left(\frac{J}{ F_{n}}\right)^2 +2F_n-F_{n-1}\;,\qquad n\ge 1\label{FnfltiJ}\\&&\cr
Y^0_{ n+1}&=&\frac{J}{ F_{n+1}}+Y^0_n\;,\qquad n\ge 1
\label{fltsqnciJ}\eeqa

Given $F_1$, $Y^0_0$, $Y^0_1$, along with the requirement that $F_0=0$, we can use (\ref{Fnflt}) and (\ref{fltsqnc}) to  generate all $F_n$ and $Y^0_n$.  We can then  plot the matrix analogue of the string radius, $R_n=\sqrt{\frac{F_{n+1}+F_n}2}$, versus $Y_n^0$, and compare it to the continuum solution (\ref{hyptraj}). Note that  the definition (\ref{capF}) demands that  $F_0=0$ and  $F_n\ge 0$ for $n>0$.    In addition, it is desirable that the solutions have $Y^0_n$  monotonically increasing with $n$. This  restricts  the allowed initial values. 

From the positivity of $F_n$ and monotonically increasing $Y^0_n$ it follows from (\ref{Jsubnflt}) that  $ J\ge 0$. 
 Actually, there is a much stronger condition, which we have previously ignored.  This condition comes from  considering the ground state $\ket{0}$.  Upon using $Y_+\ket{0}=0$ and $Y_-\ket{0}=\sqrt{F_1}\ket{1}$,  the equation of motion (\ref{matrdyncs})  for $\nu=0$ acting on the ground state gives
\beqa 0\;=\;[[Y^\mu,Y^0], Y_\mu]\ket{0}&=&\frac 12\left( [[Y_+,Y^0], Y_-]+ [[Y_-,Y^0], Y_+]\right)\ket{0}\cr&&\cr&=&\frac 12\left([Y_+,Y^0] \sqrt{F_1}\ket{1}-Y_-[Y_+,Y^0]\ket{0}- Y_+ [Y_-,Y^0]\ket{0}\right)\cr&&\cr&=&F_1(Y^0_1-Y^0_0)\ket{0}\;=\; J_1\ket{0}\;,\eeqa
using $[Y_+,Y^0]=f(\hat n+1)\left(Y^0(\hat n+1)-Y^0(\hat n)\right)\hat b$.  Alternatively, we must extend (\ref{Jsubnflt}) to include the ground state, with the consequence that  $ J= 0$.
In that case one only has  solutions, where
 either  $F_n=0 $ or  $Y^0_n=Y^0_{n-1}$, for all $n>1$, which are not suitable for describing evolving circular strings.  An  example is $Y^0_n =c_1$ and $F_n=c_2 n$, $c_1,c_2=$constants, which solves (\ref{Fnflt}) and (\ref{fltsqnc}) with $ J= 0$, but exhibits no time evolution.  

We can obtain nontrivial solutions if we introduce  sources/sinks in the equation of motion, which will break space-time symmetries. If we add a source associated with the ground state to    (\ref{matrdyncs}) 
\be [[Y^\mu,Y^\nu], Y_\mu]= {\cal J}\ket{0}\bra{0}\,\delta^\nu_0\;,\qquad {\cal J}>0\;,\label{eomonfltplss}\ee
we get the desired condition that 
  $ J= {\cal J}>0$.   The source is associated with the initial singularity in the continuum limit.

We can  classify three types of numerical solutions to the recursion relations  (\ref{Fnflt}) and (\ref{fltsqnc}) having $ {\cal J}>0$:
\begin{enumerate}

\item Those where $F_n$, and hence   $R_n$,  initially increase, reach a maximum, and subsequently decrease.

\item   Those having  $F_n$, and $R_n$, monotonically increase indefinitely.

\item An intermediate case between type 1 and type 2. 

\end{enumerate}
These cases are the matrix analogs of the continuum solutions i), ii) and iii), respectively, of the previous section.

The classification of the different solutions can be seen from summing up the  recursion relation  (\ref{FnfltiJ}).  For convenience let us first rescale $F_n$ and ${\cal J}^2$ by introducing
\be  x_n=\frac{F_n}{F_1}\qquad\quad q=\frac{{\cal J}^2}{F_1^3}\;,\ee  
assuming that $F_1\ne 0$. Then  (\ref{FnfltiJ}) becomes
\be x_{n+1}=2x_n-x_{n-1}-\frac {2q}{x_n^2}\;,\label{recrelfx}\ee
with $x_0=0$ and $x_1=1$.  Then summing (\ref{recrelfx}) from $n=1$ to $N$ gives
\be \Delta x_N=x_{N+1}-x_N=1-2q \sum_{n=1}^N\frac 1{x_n^2}\ee
Note that $\sum_{n=1}^N\frac 1{x_n^2}\ge 1$.  If  the sum $\sum_{n=1}^N\frac 1{x_n^2} $ is less than $ \frac {1}{2q}$ for all $N$  then $x_N $  is  monotonically increasing  for all $N$, defining case 2.  On the other hand, if for some $N$ the sum exceeds $ \frac {1}{2q}$, then $x_N $  
 starts decreasing, associated with case 1.  The intermediate case 3 has the sum reaching  $ \frac {1}{2q}$ when $N\rightarrow\infty$: $\;\sum_{n=1}^\infty\frac 1{x_n^2} = \frac {1}{2q}\,$.  Using the recursion relation (\ref{recrelfx}) and the initial values $x_0=0$,  $x_1=1$ it is possible to numerically determine the critical value of $q=q_c$ at which case 3 occurs.  We get
\be q_c\approx 0.1597\label{qcrit}\ee
Then case 2 occurs for $0<q<q_c$, while case 1 occurs for $q>q_c$.
Below we look at case 2 first because it is simpler.

\begin{figure}
\centering
\begin{subfigure}{.325\textwidth}
  \centering
  \includegraphics[height=2.1in,width=2.7in,angle=0]{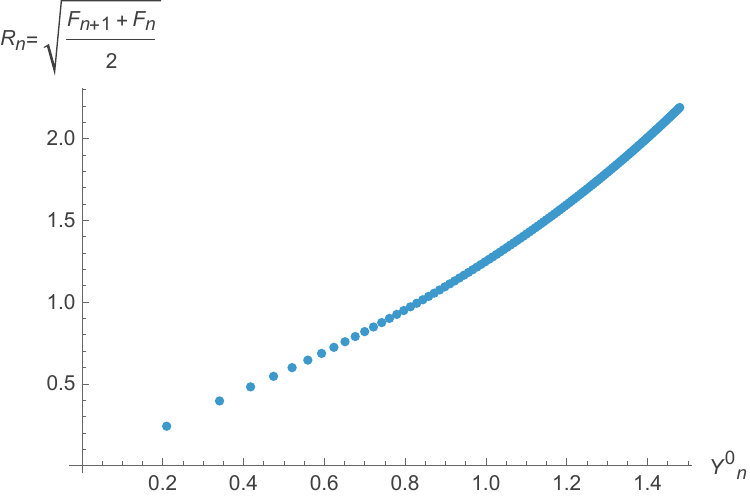}
  \caption{$R_n=\sqrt{\frac{F_{n+1}+F_n}2}$ versus $Y_n^0$\vspace{7.5pt}  }
  \label{fig:flathyp}
\end{subfigure}%
\qquad\qquad\qquad\quad
\begin{subfigure}{.325\textwidth}
  \centering
  \includegraphics[height=1.85in,width=2.5in,angle=0]{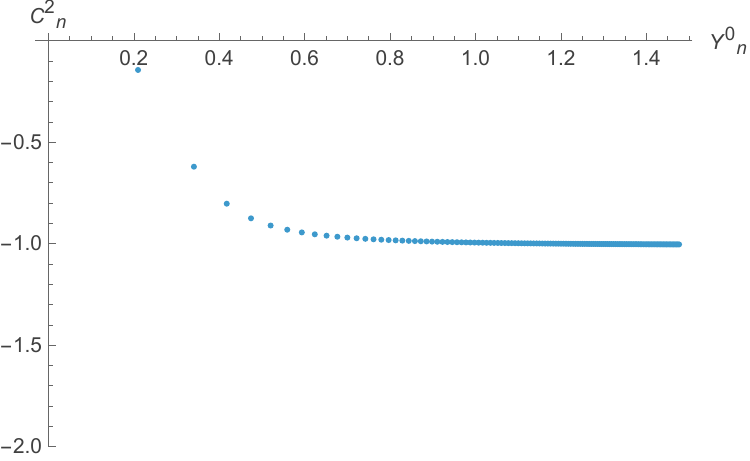}
  \caption{ $C^2_n=\frac{R_n^2}{1-\left(\frac{\Delta R_n}{\Delta Y^0_n}\right)^2}$ versus $Y_n^0$ }
  \label{fig:flatChyp}
\end{subfigure}
\caption {Plots of the solution to (\ref{fltsqnc}) for  initial values $F_0=0,\, F_1=.1154,\, Y^0_0= .21,\, Y^0_1=.34085$.  (a) gives $R_n=\sqrt{\frac{F_{n+1}+F_n}2}$ versus $Y_n^0$, which approximately discretizes the sinh function associated with $C^2<0$ in (\ref{hyptraj}). (b) gives $C^2_n=\frac{R_n^2}{1-\left(\frac{\Delta R_n}{\Delta Y^0_n}\right)^2}$ versus $Y_n^0$.  $C^2_n$ tends to $\approx -1$ as $n$ gets large.}
\label{fig:testhyp}
\end{figure}

An example of type 2 solutions is shown in Figure \ref{fig:flathyp}, where  $F_1=.1154, \,Y^0_0= .21, \,Y^0_1=.34085$ (and $F_0=0$).   The plot approximates the sinh function corresponding to $C^2<0$ in the continuum solution  (\ref{fltlsol}).   The value for the conserved quantity $q$ for this solution is $q=0.14837<q_c$. A discrete quantity analogous to $C$, or $C^2$, in (\ref{fofltspc}) can be defined, which serves as a diagnostic of the continuum approximation.   For this we  replace $\dot a$ with $\frac{\Delta R_n}{\Delta Y^0_n}=\frac{R_{n+1}-R_n}{Y^0_{n+1}-Y^0_n}$ and then  introduce   $C^2_n=\frac{R_n^2}{1-\left(\frac{\Delta R_n}{\Delta Y^0_n}\right)^2}\;$. Plotting $C_n^2$ versus $Y^0_n$ [using the above   initial values] in Figure \ref{fig:flatChyp} shows that it approaches a constant ($\approx- 1$) for large $n$, where the discrete solution behaves like  the continuum solution. 
This numerical solution satisfies the desired criteria that $F_n>0$, for $n>0$, and that $Y^0_n$  monotonically increases with $n$.

For case  1, we have to address the issue that
 \(F_n\) eventually becomes negative under formal continuation of the recursion relations.  So  these solutions cannot define Hermitian oscillator representations on the entire infinite-dimensional Hilbert space. Let us consider the possibility of a  finite-dimensional Hilbert space with basis $\{\ket{0},\ket{1},...\ket{\bar n}\}$.  Once again we must modify the free matrix equation    (\ref{matrdyncs}).\footnote{ This is because   (\ref{matrdyncs})  implies that all finite dimensional matrices $Y^\mu$ commute.  To see this take the trace of the equation of motion for $\nu=0$ times $Y^0$:
tr$ [[Y^i,Y^0], Y^i]Y^0=$tr$ [Y^i,Y^0][ Y^i,Y^0]=-$tr$ [[Y^i,Y^0]^\dagger[ Y^i,Y^0]=0$, where $i=1,2$, which yields $ [Y^i,Y^0]=0.$  Taking the trace of the equation of motion for $\nu=1$ times $Y^1$ then  gives  $ [Y^1,Y^2]=0$. }
 Here we   introduce another contribution to the right hand side of (\ref{eomonfltplss}), i.e., a sink at $n=\bar n$,  having opposite strength to  the source at $n=0$.  So the equation of motion becomes
\be [[Y^\mu,Y^\nu], Y_\mu]= {\cal J}\left(\ket{0}\bra{0}-\ket{\bar n}\bra{\bar n}\right)\,\delta^\nu_0\;,\qquad {\cal J}>0\label{indtosink}\ee
Then $ J_{\bar n+1} =F_{\bar n+1}\left(Y^0_{\bar n+1}-Y^0_{{\bar n}}\right)=0$. 
The necessity of introducing a sink for the case of finite-dimensional representations follows upon taking the trace of the matrix equations of motion. The trace of the double commutator  $ [[Y^\mu,Y^\nu], Y_\mu]$ vanishes for finite-dimensional matrices,  making (\ref{eomonfltplss}) inconsistent.  The cure is to introduce a sink to cancel out the source upon taking the trace, as is done in (\ref{indtosink}).  The sink  is associated with the final singularity in the continuum limit.

  In addition to modifying the equations of motion, we must  terminate the series in order to end up with a finite-dimensional Hermitian representation.
This can be done by imposing the  condition 
  $F_{\bar n+1}=0$,  and hence $x_{\bar n+1}=0$, $\bar n>0$.  Then $Y_-$ annihilates the top state, $Y_-\ket{\bar n}=0$, yielding an $\bar n+1$ dimensional Hilbert space.
The condition $x_{\bar n+1}=0$   will impose restrictions on the allowed initial values for  $Y^0_1$.  (We can choose   $Y^0_0=0.$)  Furthermore, it  yields a discrete spectrum for  $q>q_c$. We denote the discrete values by $q_{\bar n}$, $\bar n=1,2,3,...\,$.

For small finite dimensional representations  we can compute the real roots of $q_{\bar n}$ from (\ref{recrelfx}) and the termination conditions $x_{\bar n+1}=0$.
For the first four we get:
\beqa\bar n=1\qquad\qquad x_2=0&\qquad&q_1=1\cr&&\cr
\bar n=2\qquad\qquad x_3=0&\qquad&q_2=\frac 12\cr&&\cr
\bar n=3\qquad\qquad x_4=0&\qquad&q_3=1-\frac{u}{2}\approx 0.377924\;,\nonumber\eeqa
\centerline{where $u$ is the positive real root of $
2u^3-2u^2+u-2=0$,
giving $u\approx 1.24415$,}
\beqa
\bar n=4\qquad\qquad x_5=0&\qquad&q_4=1-\frac{v}{2}\approx 0.323395\;,\nonumber\eeqa 
\centerline{where $v$ is the positive real root of $
v^3-v^2+v-2=0$,
giving $v\approx 1.35321.\;\quad$}

\medskip
\noindent
$q_{\bar n}$ takes   largest allowed value for the $\bar n=1$ solution. We can regard  this as the ground state solution, with $\bar n=2,3,4$  associated with the first three excited states.  The discrete values  $q_{\bar n}$ computed above are greater than the critical value (\ref{qcrit}), as expected.
Upon setting $F_1=1$ and $Y_0^0=0$, the explicit expressions of the matrices $Y^0$ and $Y_+$ for the first four
finite-dimensional representations are given by
\begin{enumerate}[label={}]

\item $\bar n=1$:
\begin{equation}
Y^0=\begin{pmatrix}
0&0\\
0&1
\end{pmatrix}\;,\qquad
Y_+=\begin{pmatrix}
0&1\\
0&0
\end{pmatrix}\;.
\end{equation}

\item $\bar n=2$:
\begin{equation}
Y^0=\frac{1}{\sqrt{2}}\begin{pmatrix}
0&0&0\\
0&1&0\\
0&0&2
\end{pmatrix}\;,\qquad
Y_+=\begin{pmatrix}
0&1&0\\
0&0&1\\
0&0&0
\end{pmatrix}\;.
\end{equation}

\item $\bar n=3$:
\begin{equation}
Y^0=\sqrt{q_3}\begin{pmatrix}
0&0&0&0\\
0&1&0&0\\
0&0&1+\frac{1}{u}&0\\
0&0&0&2+\frac{1}{u}
\end{pmatrix}\;,\qquad
Y_+=\begin{pmatrix}
0&1&0&0\\
0&0&\sqrt{u}&0\\
0&0&0&1\\
0&0&0&0
\end{pmatrix}\;,
\end{equation}

\item $\bar n=4$:
\begin{equation}
Y^0=\sqrt{q_4}\begin{pmatrix}
0&0&0&0&0\\
0&1&0&0&0\\
0&0&1+\frac{1}{v}&0&0\\
0&0&0&1+\frac{2}{v}&0\\
0&0&0&0&2+\frac{2}{v}
\end{pmatrix}\;,
\qquad
Y_+=\begin{pmatrix}
0&1&0&0&0\\
0&0&\sqrt{v}&0&0\\
0&0&0&\sqrt{v}&0\\
0&0&0&0&1\\
0&0&0&0&0
\end{pmatrix}\;,
\end{equation}

\end{enumerate}

 The general solution to the recursion relation (\ref{recrelfx})  with boundary conditions  $x_0=x_{\bar n+1}=0$ is a) unique and b) reflection symmetric. For a) the proof is by contradiction.  Say that  $x_n$ and $y_n$ are two positive functions that both satisfy (\ref{recrelfx}) with the same $q$, along with boundary conditions.  Then their difference $d_n=x_n-y_n$ satisfies
$$\Delta d_{n+1}-\Delta d_{n}=\alpha_nd_n\;,\qquad \Delta d_{n}=d_n-d_{n-1}\;,\qquad \alpha_n=\frac{2q( x_n+y_n)}{x_n^2y_n^2} \;, $$ along with $d_{\bar n+1}=d_0=0$.  If $d_n$ is a nonvanishing  function away from the boundaries, there should exist at least one turning point.  If   $d_n> 0$ at the turning point then $\Delta d_{n+1}-\Delta d_{n}<0$. However, this is not possible because $\alpha_n$, and hence $\alpha_nd_n$, are positive.  If   $d_n< 0$ at the turning point then $\Delta d_{n+1}-\Delta d_{n}>0$, which is also is not possible.  Therefore, $x_n=y_n$ for all $n$.  For b) we note that the recursion relation (\ref{recrelfx}) and the boundary conditions are
 invariant under $x_n\mapsto x^R_n=x_{\bar n+1-n}$.  The property of uniqueness then means that solution is mapped back to itself by a reflection.  The uniqueness property also means that the finite-dimensional  rotationally invariant matrix solutions considered here are unique, up to an overall scale, a translation in $Y^0$ and unitary transformations.

\begin{figure}
\centering
\begin{subfigure}{.325\textwidth}
  \centering
  \includegraphics[height=2.1in,width=2.7in,angle=0]{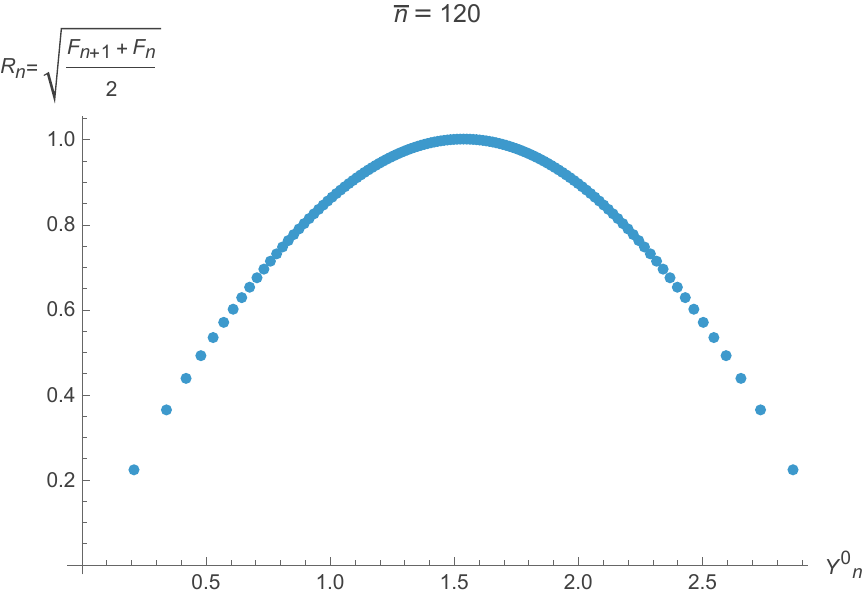}
  \caption{$R_n=\sqrt{\frac{F_{n+1}+F_n}2}$ versus $Y_n^0$, \vspace{7.5pt}  }
  \label{fig:flat}
\end{subfigure}%
\qquad\qquad\qquad\quad
\begin{subfigure}{.325\textwidth}
  \centering
  \includegraphics[height=1.85in,width=2.5in,angle=0]{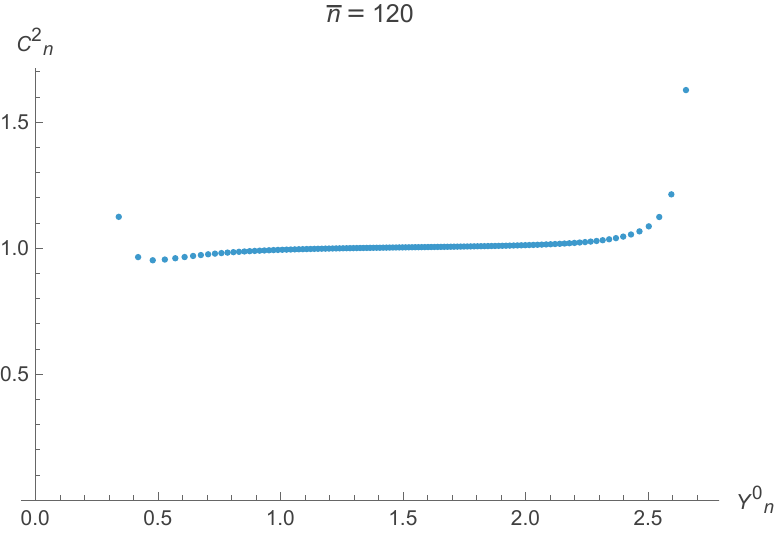}
  \caption{ $C^2_n=\frac{R_n^2}{1-\left(\frac{\Delta R_n}{\Delta Y^0_n}\right)^2}$ versus $Y_n^0$. }
  \label{fig:flatC}
\end{subfigure}
\caption {Plots of the solution to (\ref{fltsqnc}) for $\bar n=120$  with initial values $F_0=0,\, F_1=.1,\, Y^0_0= .21,\, Y^0_1=.3408405641$.  (a) shows $R_n=\sqrt{\frac{F_{n+1}+F_n}2}$ versus $Y_n^0$, which approximately discretizes the sine function in (\ref{fltlsol}). (b) shows $C^2_n=\frac{R_n^2}{1-\left(\frac{\Delta R_n}{\Delta Y^0_n}\right)^2}$ versus $Y_n^0$.  $C^2_n=1\pm.01  $ in the region $.85 \lesssim  Y^0_n\lesssim  2.1$.}
\label{fig:test}
\end{figure}

For large finite dimensional representations the above approach of solving for   real roots of $q_{\bar n}$ is more challenging.  However numerical techniques are possible, such as fine tuning the initial values $F_1$,  $Y^0_0$, $Y^0_1$ to satisfy \(x_{\bar n+1}=0\), or  $x_{\bar n+1-n}-x_n=0$ (which is a result of the reflection symmetry), within some numerical accuracy.  An example is shown in Figure \ref{fig:flat} where we plot $R_n$ versus $Y^0_n$ for $\bar n=120$.  There we set $F_1=.1$,  $Y^0_0= .21, \,Y^0_1=0.3408405641$ (and $F_0=0$).  For those values we obtain  $q_{120}\approx 0.171193>q_c$, with $x_{121}\sim10^{-6}$ and $x_{61}-x_{60}\sim10^{-9}$.  $x_{121}$ and $x_{61}-x_{60}$ can be made progressively smaller by including further significant figures for $Y^0_1$.
 The plot  in Figure \ref{fig:flat} approximates the sine function associated with the continuum solution  (\ref{fltlsol}) with $C^2>0$.  
We plot  $C_n^2$ (defined previously) versus $Y^0_n$ in Figure  \ref{fig:flatC} for the same  initial values, and it shows there is a region where $C_n^2$ is approximately constant consistent with the continuum solution. 

Except for  case 1 with small  $\bar n$, it makes sense to consider the large $n$ behavior of the solutions.  Taking the continuum approximation of the recursion relations (\ref{recrelfx}) one has the following differential equation for $x(n)$:
\be \frac {d^2 x}{dn^2}=-\frac {2q}{x^2}\;\label{cntmrecrelfx}\ee
Integrating once  shows that this describes a particle in a one dimensional $-\frac 1x$ potential\footnote{ A repulsive $\frac 1x$ potential resulted for the case of  the quantum catenoid.\cite{Arnlind:2019iik}  }
\be \left( \frac {d x}{dn}\right)^2-\frac{4q}x=c_1\;,\label{pinapot}\ee
$c_1$ being an integration constant.  $c_1>0$ leads to monotonically increasing $x(n)$, while $c_1<0$ has a turning point, associated with cases 2 and 1, respectively.  The intermediate case 3 corresponds to $c_1=0$, which leads to \be x(n)\sim \left(3\sqrt{q_c} \, n\right)^\frac 23\,,\ee $q_c$ being the critical value (\ref{qcrit}). We can make the correspondence with continuum solution after using the large $n$ limit of (\ref{fltsqnciJ}),
\be \frac {d\tau}{dn}\sim\frac {\sqrt{q_cF_1}}{x(n)}\ee  Then $\frac{dx}{d\tau}\sim \frac {2\sqrt{x}}{\sqrt{F_1}}$.  Finally, using 
$ R\sim\pm \sqrt{F_1 x}$ we get that $\frac{dR}{d\tau}\sim\pm 1$ agreeing with the singular continuum solution (\ref{singcntsl}).

Finally we remark that in general, the constant $c_1$ appearing in (\ref{pinapot})  is related to the constant $C$ of the continuum equation (\ref{fofltspc}).  This follows by doing a change the variables   $x\mapsto R$ and $n\mapsto \tau$ in (\ref{pinapot}), which yields
\be  \frac{\dot R^2-1}{R^2}=\frac {c_1}{4qF_1}\;,\ee again taking the large $n$ limit.  Upon comparing with (\ref{fofltspc}), we get the identification  of $\frac{4qF_1}{c_1}$ with $-{C^2}$.

\section{Concluding remarks}

We have shown how to obtain matrix analogues of the world sheets of circular strings. For this purpose it was necessary to introduce source terms in the matrix equations (\ref{matrdyncs}), since in their absence the conserved quantity $J$ was required to vanish, and the resulting solutions exhibited no time evolution for nonvanishing string radius. The source term in (\ref{eomonfltplss}) is associated with the initial singularity in the continuum limit. For finite-dimensional representations it was also necessary to introduce a sink, c.f. (\ref{indtosink}), to cancel the contribution of the source upon taking the trace of the matrix equations. The sink is associated with the final singularity in the continuum limit.    Loosely speaking, the source turns on the solution, and the sink turns it off.

We obtained both finite- and infinite-dimensional representations of the algebra generated by the matrices $Y^\mu$. For sufficiently large dimensions the former approximate the world sheet of an expanding and subsequently collapsing string loop, while the latter include solutions which approximate world sheets of Euclidean signature. Thus the signature of the world sheet in the continuum limit is not imposed a priori, but rather is a feature of the particular representation.

\begin{figure}[h]
    \centering
    \includegraphics[width=.9\linewidth]{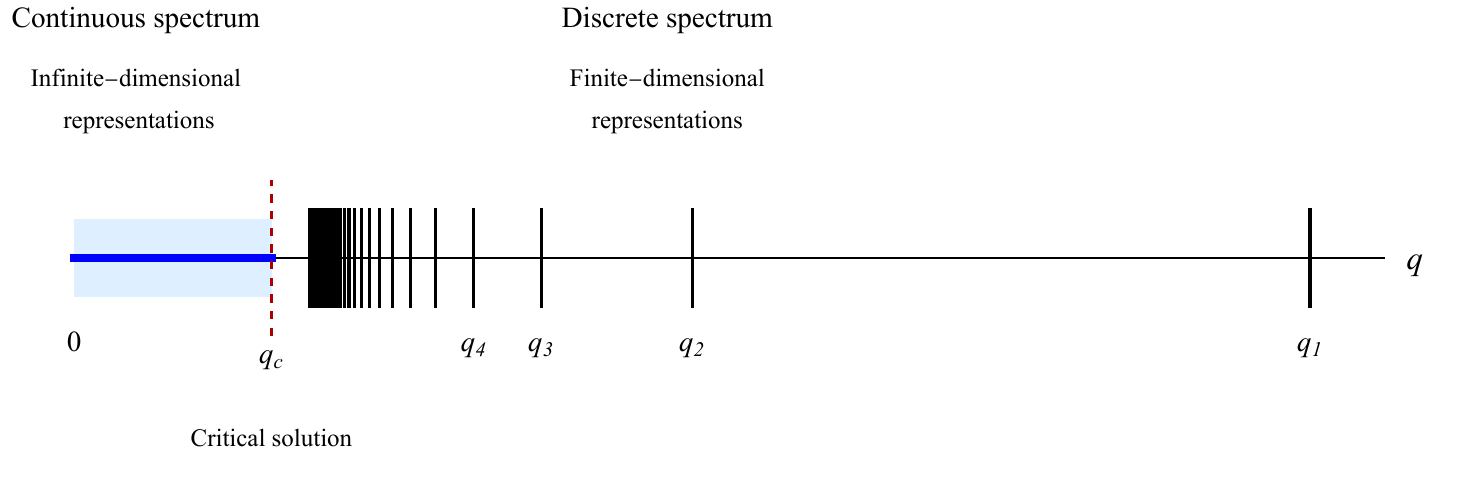}
    \caption{The continuous and discrete spectra of $q$ associated with infinite- and finite-dimensional representations, respectively. The discrete values $q_{\bar n}$, corresponding to representations of dimension $\bar n+1$, accumulate at the critical value $q_c\approx .1597$ as $\bar n\rightarrow\infty$. The critical value is associated with a singular induced metric in the continuum limit.  }
    \label{fig:qspec}
\end{figure}

The representations are characterized by a dimensionless quantity $q$, whose spectrum is plotted in Figure \ref{fig:qspec}. For $0<q<q_c$, where $q_c\approx .1597$, there are infinite-dimensional representations, while for $q>q_c$ finite-dimensional representations result for discrete values $q_{\bar n}$, $\bar n=1,2,3,\ldots$.  The maximum value is $q_1=1$, corresponding to ground state solution.  For large $\bar n$, the discrete values accumulate at $q_c$ as the dimension of the representation goes to infinity. The intermediate solution, with $q=q_c$, is of particular interest since its continuum limit has a singular induced metric, although the Poisson structure can be well defined away from the origin. For this solution the correspondence with the relativistic string breaks down.

The spectrum for $q$ is reminiscent of the energy spectrum of the hydrogen atom, with the finite- and infinite-dimensional representations being analogous to the bound and scattering states, respectively. The critical value $q_c$ plays the role of the ionization threshold separating the two parts of the spectrum. In this regard, it is interesting that an attractive Coulomb potential appears upon taking the continuum approximation of the recursion relation, cf.  (\ref{pinapot}), although here $q$ plays the role of the coupling constant rather than the energy.

A number of generalizations of this system may be possible. They include:
\begin{enumerate}

\item Removing the requirement of rotational invariance. It would be of interest to classify the continuous and discrete spectra in this more general case.

\item Adding a cubic term and a mass term to the action (\ref{SMM}). Such extensions of the matrix model have been considered previously,\cite{Jurman:2013ota,Stern:2014uea,Stern:2014aqa}  but without the inclusion of source and sink terms. One can examine how the presence of these additional terms modifies the spectrum of representations obtained here.  It has been shown that such extensions can lead to signature change.\cite{Stern:2018wud}

\item Going to a higher dimensional background. One can then also consider the possibility that the dimension of the embedded Poisson manifold is greater than two. In that case the Poisson structure may not respect all the symmetries of the embedded manifold, and the correspondence with the dynamics of extended objects in the continuum limit is expected to be more involved.

\item Finding a dynamical origin for the source and sink terms. Rather than introducing these symmetry breaking terms by hand, one can ask whether they can result from additional degrees of freedom in the matrix model. This may provide further insight into the matrix description of initial and final singularities.

\item Replacing the flat background by a curved one. In a forthcoming article we plan to  examine matrix models on de Sitter and anti-de Sitter backgrounds.\cite{futwork}  It would be of interest to see how the curvature of the background affects the results obtained here.
\end{enumerate}


\begin{thebibliography}{99}

\bibitem{Ishibashi:1996xs} 
  N.~Ishibashi, H.~Kawai, Y.~Kitazawa and A.~Tsuchiya,
  ``A Large N reduced model as superstring,''
  Nucl.\ Phys.\ B {\bf 498}, 467 (1997).

\bibitem{Steinacker:2010rh}
H.~Steinacker,
``Emergent Geometry and Gravity from Matrix Models: an Introduction,''
Class. Quant. Grav. \textbf{27}, 133001 (2010).


\bibitem{Arnlind:2012cx}
J.~Arnlind and J.~Hoppe,
``The world as quantized minimal surfaces,''
Phys. Lett. B \textbf{723}, 397-400 (2013).

\bibitem{Holstein:1940zp}
T.~Holstein and H.~Primakoff,
``Field dependence of the intrinsic domain magnetization of a ferromagnet,''
Phys. Rev. \textbf{58}, 1098-1113 (1940).

\bibitem{Manko:1996ppt}
V.~I.~Man'ko, G.~Marmo, E.~C.~G.~Sudarshan and F.~Zaccaria,
``f oscillators and nonlinear coherent states,''
Phys. Scripta \textbf{55}, 528 (1997).

\bibitem{Alexanian:2000uz}
G.~Alexanian, A.~Pinzul and A.~Stern,
``Generalized coherent state approach to star products and applications to the fuzzy sphere,''
Nucl. Phys. B \textbf{600}, 531-547 (2001).

\bibitem{Arnlind:2019iik}
J.~Arnlind, J.~Hoppe and M.~Kontsevich,
``Quantum Minimal Surfaces,''
[arXiv:1903.10792 [math-ph]].



\bibitem{Hoppe2021}
J. Hoppe,
``On the quantization of some polynomial minimal surfaces,''
arXiv:2107.03319 [hep-th].

\bibitem{HKL}
J. Hoppe, R. K\"ohl and R. Lautenbacher,
``Representations of Quantum Minimal Surface Algebras
via Kac-Moody-theory,''
arXiv:2105.03515 [math.RT].

\bibitem{FelderHoppe}
G. Felder and J. Hoppe,
``Orthogonal Polynomials with Complex Densities
and Quantum Minimal Surfaces,''
SIGMA {\bf 21}, 103 (2025),
arXiv:2504.06197.

\bibitem{Jurman:2013ota}
D.~Jurman and H.~Steinacker,
``2D fuzzy Anti-de Sitter space from matrix models,''
JHEP \textbf{01}, 100 (2014).

\bibitem{Stern:2014uea}
A.~Stern,
``Noncommutative Static Strings from Matrix Models,''
Phys. Rev. D \textbf{89}, no.10, 104051 (2014).

\bibitem{Stern:2014aqa}A.~Stern,
``Matrix Model Cosmology in Two Space-time Dimensions,''
Phys. Rev. D \textbf{90}, no.12, 124056 (2014).


\bibitem{Stern:2018wud}
A.~Stern and C.~Xu,
``Signature change in matrix model solutions,''
Phys. Rev. D \textbf{98}, no.8, 086015 (2018).

\bibitem{futwork}  A.~Stern and Chuang Xu, to appear.




\end{thebibliography}
\end{document}